\documentclass[conference]{IEEEtran}
\IEEEoverridecommandlockouts

\usepackage{cite}
\usepackage{amsmath,amssymb,amsfonts}
\usepackage{graphicx}
\usepackage{booktabs}
\usepackage{multirow}
\usepackage{tabularx}
\usepackage{amssymb}
\usepackage{url}
\usepackage{xcolor}
\usepackage{tikz}
\usetikzlibrary{backgrounds}

\usepackage{pifont}

\usetikzlibrary{arrows.meta,positioning,fit,calc}
\usepackage[colorlinks=true,linkcolor=black,citecolor=black,urlcolor=black]{hyperref}
\usepackage{enumitem}
\usepackage[linesnumbered,ruled,vlined]{algorithm2e}
\setlist[itemize]{leftmargin=10pt,itemsep=1pt,topsep=2pt}

\newcommand{\sys}{Our framework}

\newcommand{\cmark}{\ding{51}}
\newcommand{\xmark}{\ding{55}}
\newcommand{\pmark}{$\circ$}

\definecolor{c1}{RGB}{82,143,173}
\definecolor{c2}{RGB}{239,138,71}
\definecolor{c3}{RGB}{150,170,150}
\definecolor{c4}{RGB}{170,120,180}

\begin{document}
\bstctlcite{bstctl:nodash}
\title{A Discrete-Event Simulation Framework for High-Bandwidth Flash}

\author{
\IEEEauthorblockN{
Duo Zhang, Younghoon Min, Jongryool Kim}
\IEEEauthorblockA{
SK hynix America\\
San Jose, CA, USA\\
}
}

\maketitle

\begin{abstract}
Evaluating High-Bandwidth Flash (HBF) — a NAND-based device offering DRAM-like parallel interfaces and terabyte-scale capacity for AI workloads — has been impractical, as neither hardware nor faithful architectural models are widely available. We therefore built a discrete-event simulator implementing the OCP HBF v0.7.0 specification down to individual hardware resources and their sharing among concurrent requests. The simulator matches the specification's peak user bandwidth within 0.32\% on all three speed grades. Experiments reveal that HBF is highly sensitive to interference: a write stream comprising only 0.3\% of traffic degrades p99 read latency by 15×, host-side queueing alone can reach milliseconds, and program suspension must guarantee write progress. Applying our framework to 17 dense, mixture-of-experts, and multimodal LLMs, we further show that inference throughput hinges on where model weights and the KV cache reside.

\end{abstract}


\section{Introduction}
\label{sec:introduction}
Large-scale AI workloads, from LLM training and serving to retrieval-augmented generation (RAG), increase demand for both storage capacity and data bandwidth~\cite{kwon2023efficient,wang2026flashaccel,oliveira2026flint,liu2025lmcache}. LLM systems store model parameters, intermediate states, and key-value (KV) caches. Their memory footprint grows with model size, context length, and request concurrency~\cite{kwon2023efficient,li2025continuum,shao2026efficientagent}. High-bandwidth memory (HBM) supplies the bandwidth needed for efficient GPU execution, while its limited capacity motivates memory and storage hierarchies with additional capacity tiers~\cite{ha2026h3,baek2026hot,park2026tempokv}.

High-Bandwidth Flash (HBF) combines NAND flash capacity with highly parallel data paths~\cite{wang2026flashaccel,oliveira2026flint,zhong2026hbflex}. Recent studies have explored HBF for model-weight placement, KV-cache management, sparse attention, and mixture-of-experts (MoE) inference~\cite{jonnalagadda2026splash,kim2026beyond,kyung2026high,lee2026efficient}. Limited access to HBF hardware makes it difficult to evaluate these uses across architectural configurations and workloads~\cite{li2026hbfsim,hu2026hbfsim,yu2026characterizing}.

Prior work has studied HBF through analytical models, trace-driven simulation, and GPU-oriented simulation
frameworks~\cite{li2026hbfsim,hu2026hbfsim,li2026hbfsimext}. Recent studies also show that realized HBF performance depends on access patterns, data placement, and internal resource
constraints~\cite{li2026hbfsucks,zhong2026hbflex,yu2026characterizing,son2026exploring}. These factors leave an architectural question: which internal resources
limit latency and throughput for a given request stream, and how does it shift with workload and configuration?

Answering this question poses three modeling challenges. First, the simulator must capture parallel execution across NAND banks and planes alongside serialization on shared TSV and host links. Second, address mapping must resolve each request to the resources it uses, because the mapping determines which requests can proceed concurrently and which contend. Third, the simulator must expose where requests wait so that latency and throughput can be attributed to specific resources.

We present \sys{}, a discrete-event simulator guided by the OCP HBF v0.7.0 specification. \sys{} maps requests onto a hierarchy of HBF resources and schedules their execution through explicit resource state transitions. It models page buffering, NAND read and program operations, and contention for shared data paths. The simulator supports configurable workloads, timing parameters, and hardware configurations to study how access patterns and data placement affect performance.

This paper makes three contributions:
\begin{itemize}
\item We identify the architectural resources, protocol behaviors, and validation targets in OCP HBF v0.7.0.
\item We build \sys{} to model the UCIe/AoU link, base die, TSVs, and NAND resource contention, and validate it performance.
\item We quantify write interference across NAND timings and assess how weight and KV-cache placement affect bandwidth utilization across 17 LLMs.
\end{itemize}
\section{Background}
\label{sec:bg}

\subsection{The OCP HBF Specification}
HBF is defined as a non-coherent, memory-centric flash device placed next to the xPU~\cite{ocp2026hbf}. A cube exposes up to 16 independent host channels; each channel is one UCIe-A $\times$64 module with a full-duplex mainband and a 1-bit sideband at 800\,MHz, and owns an independent set of NAND dies. Table~\ref{tab:ssdhbf} contrasts HBF with an NVMe SSD. Three categories differences shape the simulator. First, the host protocol is AXI carried in UCIe Format-6 flits rather than NVMe over PCIe, so link efficiency depends on how AXI headers and data are packed. Second, there is no FTL: the host addresses a channel-local linear space, the base die stripes 4\,KiB device logical units (DLUs) over banks and dies, and writes must be 4\,KiB, non-posted and sequential within a NAND block, with automatic erase on page 0 and per-command error codes. Third, parallelism is exposed
deliberately: reads of 64\,B--4\,KiB are served by 16 banks per channel, each holding two cache buffers, and the vendors develop HBF with independent plane reads in which every plane can sense a different page.

\begin{table}[t]
\caption{NVMe SSD vs.\ HBF (OCP v0.7.0~\cite{ocp2026hbf}).}
\label{tab:ssdhbf}
\footnotesize
\setlength{\tabcolsep}{3pt}
\begin{tabular}{@{}p{0.2\columnwidth}p{0.36\columnwidth}p{0.4\columnwidth}@{}}
\toprule
& \textbf{NVMe SSD} & \textbf{HBF} \\
\midrule
Attachment & board, PCIe/NVMe & in-package, UCIe-A $\times$64 + AXI (AoU) \\
Bandwidth & $\approx$14\,GB/s (Gen5 $\times$4) & 48/96/192\,GB/s per channel; 0.384--3.072\,TB/s per cube \\
Read unit & LBA blocks (4\,KiB+) & 64\,B--4\,KiB, no 4\,KiB page crossing \\
Write unit & any LBA, out-of-place (FTL) & 4\,KiB, non-posted, sequential in block, auto-erase \\
Mapping & FTL, GC & direct local address, DLU striping, no GC \\
Parallelism & channels $\times$ ways $\times$ planes & 16 ch.\ $\times$ 16 banks $\times$ independent planes \\
Buffers & DRAM cache & 2 cache buffers per bank; optional scratchpad \\
Errors & NVMe status & per-command codes (spec Tables 12/13) \\
Management & admin queue & sideband, CSR/MMIO, thermal throttling \\
\bottomrule
\end{tabular}
\end{table}

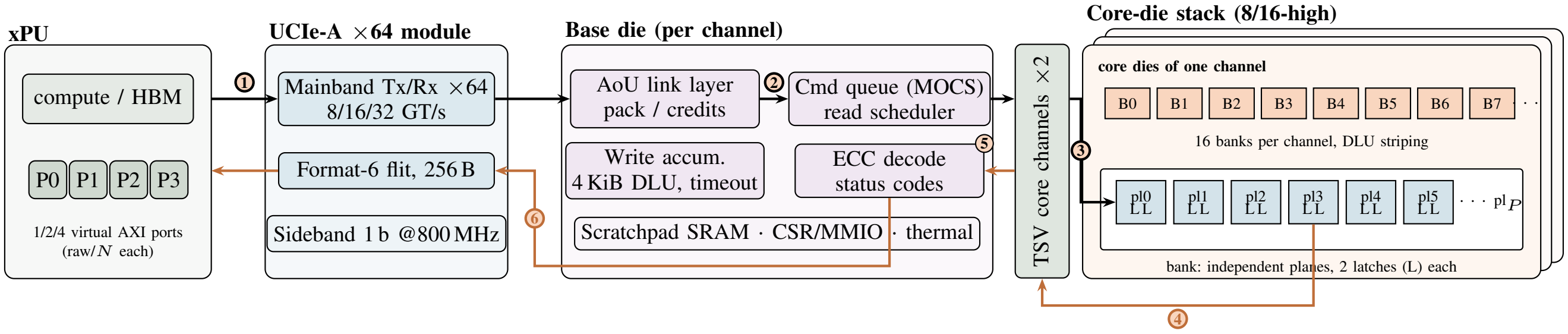
\begin{figure*}[t]
\centering
\begin{tikzpicture}[
  font=\scriptsize, >={Stealth[length=4pt]},
  blk/.style={draw, rounded corners=2pt, align=center, inner sep=2pt, fill=white},
  grp/.style={draw, rounded corners=3pt},
  glab/.style={font=\scriptsize\bfseries, anchor=south west, inner sep=1pt},
  num/.style={circle, draw, fill=c2!35, inner sep=0.5pt, font=\tiny\bfseries}]
\draw[grp, fill=c3!8] (0,0) rectangle (2.3,2.6);
\node[glab] at (0,2.6) {xPU};
\node[blk, minimum width=1.9cm, minimum height=0.55cm, fill=c3!25] at (1.15,2.0) {compute / HBM};
\foreach \i in {0,...,3} {\node[blk, minimum width=0.42cm, minimum height=0.42cm, fill=c3!45] (p\i) at (0.48+0.45*\i,1.1) {P\i};}
\node[font=\tiny, align=center] at (1.15,0.4) {1/2/4 virtual AXI ports\\(raw/$N$ each)};
\draw[grp, fill=c1!6] (2.9,0) rectangle (5.6,2.6);
\node[glab] at (2.9,2.6) {UCIe-A $\times$64 module};
\node[blk, minimum width=2.4cm, minimum height=0.55cm, fill=c1!20] (mb) at (4.25,2.0) {Mainband Tx/Rx $\times$64\\8/16/32 GT/s};
\node[blk, minimum width=2.4cm, minimum height=0.4cm, fill=c1!20] (fl) at (4.25,1.2) {Format-6 flit, 256\,B};
\node[blk, minimum width=2.4cm, minimum height=0.4cm, fill=c1!10] (sb) at (4.25,0.5) {Sideband 1\,b @800\,MHz};
\draw[grp, fill=c4!5] (6.2,0) rectangle (11.0,2.6);
\node[glab] at (6.2,2.6) {Base die (per channel)};
\node[blk, minimum width=2.1cm, minimum height=0.55cm, fill=c4!18] (ll) at (7.35,2.0) {AoU link layer\\pack / credits};
\node[blk, minimum width=2.1cm, minimum height=0.55cm, fill=c4!18] (cq) at (9.85,2.0) {Cmd queue (MOCS)\\read scheduler};
\node[blk, minimum width=2.1cm, minimum height=0.55cm, fill=c4!18] (wb) at (7.35,1.2) {Write accum.\\4\,KiB DLU, timeout};
\node[blk, minimum width=2.1cm, minimum height=0.55cm, fill=c4!18] (ecc) at (9.85,1.2) {ECC decode\\status codes};
\node[blk, minimum width=4.4cm, minimum height=0.32cm, fill=c4!8] at (8.6,0.5) {Scratchpad SRAM $\cdot$ CSR/MMIO $\cdot$ thermal};
\node[blk, minimum width=0.6cm, minimum height=2.6cm, fill=c3!30, anchor=south] (tsv) at (11.55,0) {\rotatebox{90}{TSV core channels $\times$2}};
\draw[grp, fill=c2!4] (12.25,0.18) rectangle (17.35,2.78);
\draw[grp, fill=c2!4] (12.12,0.09) rectangle (17.22,2.69);
\draw[grp, fill=c2!8] (12.0,0) rectangle (17.1,2.6);
\node[glab] at (12.0,2.78) {Core-die stack (8/16-high)};
\node[font=\tiny\bfseries, anchor=north west] at (12.05,2.55) {core dies of one channel};
\foreach \b in {0,...,7} {\node[draw, fill=c2!35, minimum width=0.5cm, minimum height=0.34cm, inner sep=0pt, font=\tiny] (b\b) at (12.5+0.58*\b,1.95) {B\b};}
\node[font=\tiny] at (16.95,1.95) {$\cdots$};
\node[font=\tiny, anchor=north] at (14.55,1.72) {16 banks per channel, DLU striping};
\draw[rounded corners=1pt, fill=white] (12.2,0.32) rectangle (16.9,1.22);
\foreach \p in {0,...,5} {\node[draw, fill=c1!25, minimum width=0.55cm, minimum height=0.48cm, inner sep=0pt, font=\tiny, align=center] (pl\p) at (12.65+0.64*\p,0.85) {pl\p\\[-2pt]L\,L};}
\node[font=\tiny] at (16.55,0.85) {$\cdots$\,pl$_P$};
\node[font=\tiny, anchor=north] at (14.55,0.32) {bank: independent planes, 2 latches (L) each};
\draw[->, thick] (2.3,2.0) -- node[above=2pt, num] {1} (mb.west);
\draw[->, thick] (mb.east) -- (ll.west);
\draw[->, thick] (ll.east) -- node[above=2pt, num] {2} (cq.west);
\draw[->, thick] (cq.east) -- (tsv.west |- cq.east);
\draw[->, thick] (tsv.east |- cq.east) -- (11.98,2.0) -- node[pos=0.5,num] {3} (11.98,0.85) -- (pl0.west);
\draw[->, thick, c2!80!black] (pl3.south) -- (pl3.south |- 0,-0.3) -- (11.55,-0.3) node[pos=0.5, below=1pt, num] {4} -- (tsv.south);
\draw[->, thick, c2!80!black] (tsv.west |- ecc.east) -- (ecc.east);
\node[num] at (ecc.north east) {5};
\draw[->, thick, c2!80!black] (ecc.south) -- (9.85,0.14) -- (5.9,0.14) -- node[pos=0.5,num] {6} (5.9,1.2) -- (fl.east);
\draw[->, thick, c2!80!black] (fl.west) -- (2.3,1.2);
\end{tikzpicture}
\vspace{-10pt}
\caption{HBF organization in OCP v0.7.0 and the read dataflow}
\label{fig:arch}
\end{figure*}

Figure~\ref{fig:arch} shows the organization and the read data flow that \sys{} reproduces. An AXI read (AR) travels over the UCIe mainband \ding{172}, is decoded by the base die and queued subject to the Maximum Outstanding Commands (MOCS) limit \ding{173}; a page that is not already latched is sensed by its plane into a latch in $t_R$ \ding{174}; the page crosses a TSV core channel \ding{175}, is ECC-decoded \ding{176}, and returns as R beats packed into flits \ding{177}. Writes reverse the path: 64\,B beats or 4\,KiB bursts are accumulated into a DLU in the base die, programmed in $t_\mathrm{PROG}$, and acknowledged only afterwards.

\subsection{Existing HBF Simulators}
Table~\ref{tab:related} positions \sys{} against simulators used for HBF studies. SSD simulators such as MQSim~\cite{tavakkol2018mqsim}, SSDSim~\cite{hu2011performance}, SimpleSSD/Amber~\cite{jung2018simplessd,gouk2018amber} and FEMU~\cite{li2018case} model channels, dies and planes but assume an NVMe host, an FTL and SSD-class timing. HBFSim~\cite{hu2026hbfsim} executes real LLM workloads on a GPU and applies HBF timing online; it reuses MQSim's flash media model and calibrates on
the paging path of a commodity NVMe SSD because the specification publishes no sense time; planes, the UCIe link and speed grades are not modeled. HBF-Sim~\cite{li2026hbfsimext} is a tick-driven Accel-Sim extension with per-subarray read/program/erase timers, two page buffers per subarray and a logic-die page cache; it follows the specification's access semantics, but the host link is an abstract per-channel bandwidth credit, and dies, planes, banks, TSVs and speed grades are not represented. FlashAccel~\cite{wang2026flashaccel} reasons explicitly about plane-level parallelism (e.g., 4,916 planes at 4\,\textmu s to match 4.8\,TB/s) inside an architecture
co-design evaluated with an event-driven simulator. System-level studies~\cite{ha2026h3,ha2026hypaic,yu2026characterizing,kim2026beyond,an2026when,kyung2026high,atassi2026hardware,li2026hbfsucks} focus on HBM--HBF placement and scheduling and describe HBF by device-level parameters. Memory simulators such as DRAMsim3~\cite{li2020dramsim3} and Ramulator~2.0~\cite{luo2024ramulator} target DRAM protocols. To our knowledge, no prior tool combines a spec-derived UCIe/AoU link, the bank/plane/latch hierarchy, TSV and base-die resources,
the HBF write protocol, and validation against the specification's published performance.

\begin{table*}[t]
\caption{Simulators used for HBF studies
  (\cmark{} modeled, \pmark{} partial/abstracted,
  \xmark{} not modeled, -- not described).}
\label{tab:related}
\centering
\footnotesize
\setlength{\tabcolsep}{3pt}
\renewcommand{\arraystretch}{1.12}
\begin{tabularx}{\textwidth}{@{}
  >{\raggedright\arraybackslash}p{0.18\textwidth}
  *{7}{>{\centering\arraybackslash}X}
  @{}}
\toprule
& \textbf{OCP HBF basis}
& \textbf{Bank/plane/ latch hierarchy}
& \textbf{TSV \& base die}
& \textbf{UCIe/AoU link, speed grades}
& \textbf{Contention model}
& \textbf{Write protocol \& error codes}
& \textbf{Validated vs.\ spec numbers} \\
\midrule
\mbox{SSD simu.} \cite{tavakkol2018mqsim,hu2011performance,gouk2018amber,li2018case}
& \xmark{}
& \pmark{} (SSD)
& \xmark{}
& \xmark{} (NVMe)
& DES / emulation
& \pmark{} (FTL)
& \xmark{} \\

HBFSim \cite{hu2026hbfsim}
& \pmark{} (config.)
& \pmark{} (MQSim media)
& \xmark{}
& \xmark{}
& SSD-calibrated curve
& \pmark{}
& \xmark{} \\

HBF-Sim \cite{li2026hbfsimext}
& \pmark{} (semantics)
& \pmark{} (subarrays)
& \pmark{} (page cache)
& \xmark{} (BW credit)
& Tick-driven
& \pmark{}
& \xmark{} \\

FlashAccel \cite{wang2026flashaccel}
& --
& \pmark{} (planes)
& --
& --
& Event-driven
& --
& \xmark{} \\
\midrule

\textbf{\sys{} (ours)}
& \cmark{}
& \cmark{}
& \cmark{}
& \cmark{}
& DES
& \cmark{}
& \cmark{} \\
\bottomrule
\end{tabularx}
\end{table*}

\subsection{Modeling and Validation Requirements of Simulator}
Two observations guide the design. First, the specification constrains the \emph{interface} precisely (lanes, rates, flit format, AXI port arithmetic, bandwidth per grade) but leaves the \emph{media} open: tR, tPROG, planes per bank, TSV width and ECC are vendor specific and confidential, so they must
be parameters. Second, the specification contains internal relationships that a correct model must reproduce, e.g., two numbers for link efficiency (75\% in~\cite[Table~2]{ocp2026hbf} and 188/256\,=\,73.4\% in~\cite[\S5.1.2]{ocp2026hbf}), which we show to correspond to 10 versus 15 link-layer bytes per flit, and AXI port bandwidths of raw/$N$. 

\section{\sys{} Overview}
\label{sec:design}

\begin{figure*}[t]
\centering
\usetikzlibrary{positioning,arrows.meta,fit,calc}
\providecolor{c1}{RGB}{82,143,173}\providecolor{c2}{RGB}{239,138,71}\providecolor{c3}{RGB}{150,170,150}\providecolor{c4}{RGB}{170,120,180}
\begin{tikzpicture}[font=\scriptsize, >={Stealth[length=4pt]},
  io/.style={draw, rounded corners=2pt, align=center, fill=c3!22, minimum width=2.4cm, minimum height=0.8cm, inner sep=1pt},
  eng/.style={draw, rounded corners=2pt, align=center, fill=c1!18, minimum width=2.2cm, minimum height=0.95cm, inner sep=1pt},
  aux/.style={draw, rounded corners=2pt, align=center, fill=c4!15, minimum width=1.5cm, minimum height=0.7cm, inner sep=1pt},
  outb/.style={draw, rounded corners=2pt, align=center, fill=c2!20, minimum width=2.5cm, minimum height=0.8cm, inner sep=1pt},
  arr/.style={->, thick}]
\node[io] (in1) at (1.2,2.25) {\textbf{Spec configuration}\\SG, modules, stack, ports};
\node[io] (in2) at (1.2,1.2) {\textbf{Product parameters}\\$t_R$, $t_\mathrm{PROG}$, planes, TSV};
\node[io] (in3) at (1.2,0.1) {\textbf{Workloads}\\synthetic, trace, LLM W/KV};
\node[aux] (pg) at (3.75,1.725) {Platform\\generator};
\node[aux] (wg) at (3.75,0.1) {Workload\\actors};
\node[eng] (host) at (6.25,2.2) {\textbf{Host/AXI}\\IDs, MOCS credits,\\rd/wr queues};
\node[eng] (ucie) at (8.85,2.2) {\textbf{UCIe/AoU}\\flit packing, replay,\\sideband, link init.};
\node[eng] (base) at (11.45,2.2) {\textbf{Base die}\\queue, scheduler,\\write accum., ECC};
\node[eng, fill=c4!15] (obs) at (6.25,0.95) {\textbf{Observability}\\breakdown, events,\\rule checker};
\node[eng] (nand) at (8.85,0.95) {\textbf{NAND}\\bank/plane/latch\\FSMs, suspend};
\node[eng] (tsv) at (11.45,0.95) {\textbf{TSV}\\FIFO core-channel\\buses};
\node[draw, rounded corners=2pt, fill=c3!12, minimum width=7.4cm, minimum height=0.45cm, align=center] (sg) at (8.85,0.0)
  {\textbf{SimGrid C API}: hosts $\cdot$ max--min links $\cdot$ actors $\cdot$ mailboxes $\cdot$ semaphores};
\node[draw, dashed, rounded corners=4pt, fit=(host)(base)(sg)(obs), inner sep=4pt, label={[font=\scriptsize\bfseries, inner sep=1pt]north:HBF-DES engines}] (box) {};
\node[outb] (o1) at (14.65,2.2) {\textbf{Performance}\\BW, latency p50--p99.9};
\node[outb] (o2) at (14.65,1.15) {\textbf{Attribution}\\breakdown, utilization};
\node[outb] (o3) at (14.65,0.1) {\textbf{Correctness}\\events, status, violations};
\draw[arr] (in1.east) -- ([yshift=5pt]pg.west);
\draw[arr] (in2.east) -- ([yshift=-5pt]pg.west);
\draw[arr] (in3.east) -- (wg.west);
\draw[arr] (pg.east) -- (box.west |- pg.east);
\draw[arr] (wg.east) -- (box.west |- wg.east);
\draw[<->, thick] (host) -- (ucie); \draw[<->, thick] (ucie) -- (base);
\draw[<->, thick] (base) -- (tsv); \draw[<->, thick] (tsv) -- (nand);
\draw[arr] (box.east |- o1) -- (o1.west); \draw[arr] (box.east |- o2) -- (o2.west); \draw[arr] (box.east |- o3) -- (o3.west);
\end{tikzpicture}
\caption{Overview of \sys{}: inputs, building blocks, SimGrid substrate and outputs.}
\label{fig:overview}
\end{figure*}
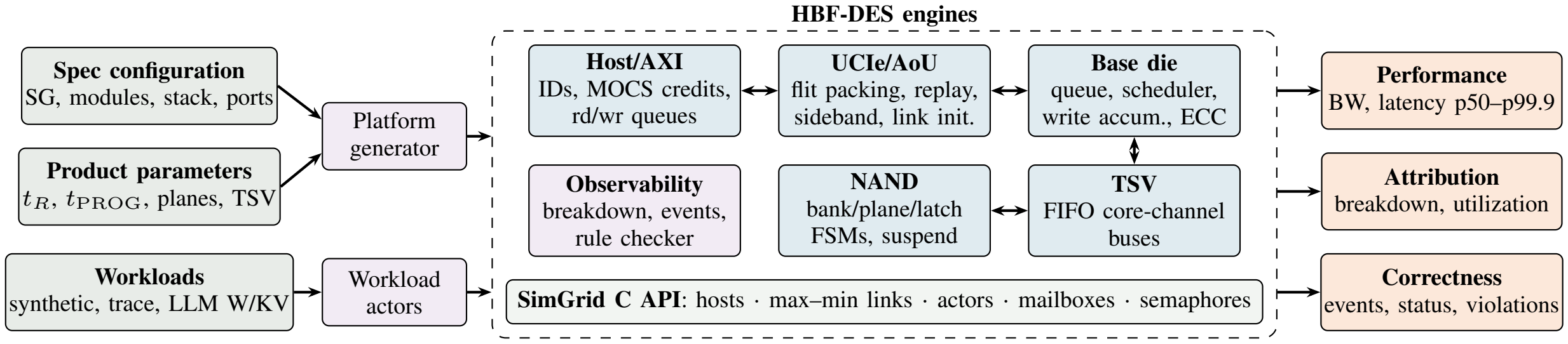

Figure~\ref{fig:overview} shows the organization of \sys{}. 
It models the device itself as a set of interacting resources on top of SimGrid~\cite{casanova2014versatile}, derived by sorting each statement of the specification into one of four roles. \emph{Constants} fix the structure (16 channels, $\times$64 lanes at 8/16/32\,GT/s, 256\,B flits, 1/2/4 AXI ports, 4\,KiB pages, 16 banks per channel). \emph{Open parameters}, such as NAND timing, planes, TSV width and ECC, are configuration values with documented defaults. \emph{Rules}---alignment, no read across a 4\,KiB page, sequential 4\,KiB writes, the pending-DLU limit, legal grade/port combinations---are enforced by the model and reported by a rule checker.

\subsection{Building-Block Library}
\sys{} engine provides six blocks that are composed into a channel and replicated per channel.
\textbf{Host/AXI} owns one worker actor per outstanding AXI ID, optional separate read and write queues, and the MOCS
credits. \textbf{UCIe/AoU} carries AXI messages over the mainband, the sideband and the link-initialization sequence
(\S\ref{sec:link}). \textbf{Base die} decodes commands, maps addresses (DLU\,=\,local address\,$\gg$\,12, bank\,=\,DLU
mod 16~\cite[\S4.6]{ocp2026hbf}), schedules regular and batch reads, accumulates writes and runs ECC. \textbf{TSV} provides the core channels between base and core dies. \textbf{NAND} instantiates banks, independent planes and two latches per plane, with optional die command interfaces, power limits on concurrent senses or programs, and program suspension.
\textbf{Observability} records events and checks rules.

Every block is built from only three kinds of resources, each mapped to a SimGrid primitive. \emph{Shared-bandwidth} resources are links whose concurrent transfers are shared by the CM02 max--min model, validated against packet-level simulation~\cite{velho2013validity}; \emph{exclusive, ordered}
resources are FIFO semaphores; \emph{fixed-function} operations are actor sleeps. Data moves as mailbox transfers
along the route xPU\,$\rightarrow$\,UCIe\,$\rightarrow$\,base die\,$\rightarrow$\,TSV\,$\rightarrow$\,core die. Because
no block contains a hand-written timing formula, contention between blocks is resolved by the engine, and a new
block only has to declare which resources it holds.

\subsection{Specification-Faithful Link Model}\label{sec:link}
Prior HBF simulators abstract the host link as a bandwidth~\cite{li2026hbfsimext} or omit it~\cite{hu2026hbfsim}. \sys{} instead reproduces the AXI-over-UCIe packing of the specification, but without simulating individual flits: each
AXI message is converted into the bytes it occupies on the wire. With a 256\,B Format-6 flit whose link-layer payload
is $250-\ell$ bytes ($\ell$ link-layer bytes per flit) and a packing granule $g=16$\,B, a message with $d$ data and
$h$ header bytes occupies
\begin{equation}
w(d,h) = \left\lceil \frac{d+h}{g}\right\rceil g \cdot \frac{256}{250-\ell} \cdot \bigl(1+N_{r}\,p_\mathrm{flit}\bigr),
\label{eq:wire}
\end{equation}
where the last factor accounts for replays of $N_r$ flits at flit error probability $p_\mathrm{flit}$. A 4\,KiB read
returns $w(4096,5)=5462$\,B, i.e., 75.0\% efficiency for $\ell=10$ and 73.4\% for $\ell=15$, which reconciles the two
efficiencies quoted by the specification~\cite[Table~2, \S5.1.2]{ocp2026hbf}. The model is exact for bandwidth and replaces about
21 flit events per 4\,KiB response by one transfer. Each AXI port has its own link of raw/$N$, the sideband is a
1-bit link with register round trips, and link initialization runs its four stages per channel.

\subsection{Request Execution and Contention}
A read follows the data flow of Fig.~\ref{fig:arch}: command decode (23\,ns), a plane sense (2\,\textmu s), a TSV
transfer (34\,ns), ECC (100\,ns) and data-out over UCIe, i.e., $L_0=2181.4$\,ns in isolation. Concurrent requests change
this sequence only through the resources they share. In a run of four simultaneous 4\,KiB reads on one SG3 channel, a
read to a bank behind the other TSV channel proceeds in parallel, but because both return at the same time they share
the UCIe output link and data-out takes 50 instead of 24\,ns; a read to another plane of the same bank senses in
parallel but waits 34\,ns for the TSV channel; and a read to another page of the same plane waits for the first sense
to finish, which nearly doubles its latency (4.18\,\textmu s). Each of these delays is produced by a semaphore or a
shared link; none is specified in advance.

Three state machines give these resources their semantics (Fig.~\ref{fig:fsm}). A \emph{page} in a latch is
\textsc{Invalid}, \textsc{Sensing} or \textsc{Valid}; a request for a page being sensed joins its waiters, and a request
for a valid page is served from the latch (181\,ns instead of 2181\,ns), so sub-page reads of 64\,B--4\,KiB are not
charged a sense each. A \emph{plane} serves operations in arrival order, as the specification's strict per-bank order
requires. With suspension enabled, a read arriving during a program moves the plane to \textsc{Suspended} after
$t_\mathrm{susp}$; the plane then serves the queued reads and resumes after $t_\mathrm{res}$. Suspension is preemption
inside a discrete-event simulation, so the plane removes the waiting reads from its queue without yielding
simulated time in between, and a minimum program slice bounds how often a program can be preempted.

\begin{figure}[t]
\centering
\begin{tikzpicture}[font=\scriptsize, >={Stealth[length=4pt]},
  st/.style={draw, rounded corners=5pt, fill=c1!18, minimum height=0.46cm, minimum width=1.3cm, align=center, inner sep=2pt},
  er/.style={draw, rounded corners=5pt, fill=c2!25, minimum height=0.42cm, minimum width=1.1cm, align=center, inner sep=2pt},
  ttl/.style={font=\scriptsize\bfseries, anchor=west},
  lab/.style={font=\tiny, align=center, inner sep=1pt}]
\node[ttl] at (-0.75,1.15) {(a) Page in a latch};
\node[st] (pi) at (0,0.5) {Invalid};
\node[st] (ps) at (3.0,0.5) {Sensing};
\node[st] (pv) at (6.0,0.5) {Valid};
\draw[->] (pi) -- node[lab, above] {miss} (ps);
\draw[->] (ps) -- node[lab, above] {$t_R$ done} (pv);
\draw[->] (pv.south) .. controls (6.0,-0.2) and (0,-0.2) .. node[lab, below] {evict: no users, LRU} (pi.south);
\draw[->] (ps.north east) .. controls (3.5,1.05) and (2.5,1.05) .. node[lab, above] {hit: join waiters} (ps.north west);
\draw[->] (pv.north east) .. controls (6.5,1.05) and (5.5,1.05) .. node[lab, above] {hit: serve} (pv.north west);
\node[ttl] at (-0.75,-0.75) {(b) Plane (FIFO, strict per-bank order)};
\node[st] (id) at (0,-1.55) {Idle};
\node[st] (se) at (3.0,-1.25) {Sense};
\node[st] (pr) at (3.0,-2.05) {Program /\\[-1pt]Erase};
\node[er, minimum width=1.3cm] (su) at (6.0,-2.05) {Suspended};
\draw[->] (id) -- node[lab, above, sloped] {read} (se);
\draw[->] (id) -- node[lab, below, sloped] {DLU / erase} (pr);
\draw[->] (se.east) -- ++(0.35,0) node[lab, right] {done: Idle};
\draw[->] ([yshift=2pt]pr.east) -- node[lab, above] {read; $t_\mathrm{susp}$} ([yshift=2pt]su.west);
\draw[<-] ([yshift=-3pt]pr.east) -- node[lab, below] {$t_\mathrm{res}$} ([yshift=-3pt]su.west);
\node[lab, anchor=north] at (4.5,-2.5) {next suspend only after min.\ slice, $\le$ max suspends};
\node[ttl] at (-0.75,-3.05) {(c) Device logical unit (4\,KiB write)};
\node[st] (ac) at (0,-3.75) {Accum};
\node[st] (pg) at (3.0,-3.75) {Program};
\node[st] (dn) at (6.0,-3.75) {Done};
\node[er] (e1) at (-0.35,-4.65) {0x1/0x2/0x4};
\node[er] (e5) at (1.3,-4.65) {0x5};
\node[er] (e6) at (3.0,-4.65) {0x6};
\draw[->] (ac) -- node[lab, above] {all 64 beats} (pg);
\draw[->] (pg) -- node[lab, above] {$t_\mathrm{PROG}$, B resp.} (dn);
\draw[->] ([xshift=-8pt]ac.south) -- node[lab, left] {accept} ([xshift=3pt]e1.north);
\draw[->] ([xshift=8pt]ac.south) -- node[lab, right] {timeout} (e5.north);
\draw[->] (pg) -- node[lab, right] {out of order} (e6);
\end{tikzpicture}
\caption{State machines of \sys{}}
\label{fig:fsm}
\end{figure}

\subsection{Write Protocol and Compliance Checking}
Writes follow the non-posted protocol of~\cite[\S5.4]{ocp2026hbf}. A DLU accumulates 64\,B beats in \textsc{Accum} under a timeout and is
either rejected (0x1 address, 0x2 overlap, 0x4 table full, 0x5 timeout, 0x6 out of order) or programmed; all AXI
commands of the DLU complete together after the program, and a read that hits a pending DLU returns the buffered data
or 0xA. Writes therefore hold AXI IDs, pending-DLU slots and planes for $t_\mathrm{PROG}$, the root of the interference
studied in \S\ref{sec:mixed}. Independently of the device model, a rule checker reports configurations and requests
that the specification does not allow, such as an illegal number of modules for a speed grade or a read that
crosses a 4\,KiB page.

\subsection{Programmability and Extensibility}
Every parameter is a \texttt{key=value} pair, and each workload is a small actor program (Fig.~\ref{fig:usage}).
Synthetic workloads cover sequential and random streams and open-loop mixed read/write traffic; traces replay
timed requests with channel-local or cube-global addresses; the LLM generator derives per-layer weight and KV-cache
reads from a model description, including router-dependent expert reads. Extending \sys{} with a new block or policy
takes four steps: (1) declare its parameters in the configuration table; (2) choose for each of its resources a
link, a semaphore or a sleep; (3) attach an actor that implements its behavior; and (4) emit its timestamps so that
it appears in the latency breakdown. The optional base-die read buffer, per-die power limits and program suspension
were added in this way.

\begin{figure}[t]
\scriptsize
\hrule\vspace{2pt}
\begin{verbatim}
# spec configuration (constants)
speed_grade=3 n_channels=16 axi_ports=4
# product parameters (open)
t_read=2e-6 planes_per_bank=8 latches=2
t_prog=100e-6 core_channels=2 prog_suspend=1
# workloads
workload=openmix rd_bw=80e9 wr_bw=0.5e9
workload=trace file=req.txt  # t kind ch addr size
workload=llm window=2 mix=<model>:<layers>:...
\end{verbatim}
\vspace{-4pt}\hrule
\caption{Configuring \sys{}}
\label{fig:usage}
\end{figure}

\subsection{Run-time Profiling}
Every request records nine timestamps (issue, host start, command decoded, sense start and end, TSV start and end,
ECC ready, done). For a request that triggered its own sense, the eight intervals---host queue, command, plane queue,
sense, TSV wait, TSV transfer, ECC, data-out---sum exactly to its end-to-end latency, so a tail latency can be traced to
the resource that caused it. \sys{} also reports per-resource utilization, status-code
histograms and per-request event logs. Random choices use a seeded generator, so runs are deterministic. The model code is written against the SimGrid C API and runs on libsimgrid.

\section{Evaluation}
\label{sec:eval}

Table~\ref{tab:params} lists the parameters. Interface parameters come from the specification;
media parameters are not public, so they are assumptions (independent plane reads, two latches per plane), several of
which we sweep. Unless stated otherwise we use SG3; the plane count satisfies the bandwidth bound of \S\ref{sec:bg}.

\begin{table}[t]
\caption{Simulation parameters (S: specification, A: assumption, swept where marked $\dagger$).}
\label{tab:params}
\footnotesize
\setlength{\tabcolsep}{3pt}
\begin{tabular}{@{}lll@{}}
\toprule
\textbf{Parameter} & \textbf{Value} & \textbf{Src.} \\
\midrule
UCIe rate / lanes / flit & 8, 16, 32\,GT/s / $\times$64 / 256\,B & S \\
Link-layer bytes per flit $\ell$, granule $g$ & 10 (15 for spec \S5.1.2), 16\,B & S/A \\
AoU headers R/W/AR/AW/B & 5/1/10/10/5\,B & A \\
Modules $\times$ stack (SG1/2/3) & 8$\times$8 / 16$\times$16 / 16$\times$16 & S \\
Banks per channel, dies per channel & 16, 4 & S \\
Planes per bank, latches per plane & 8$^\dagger$, 2 & A \\
$t_R$ & 2\,\textmu s$^\dagger$ & A \\
$t_\mathrm{PROG}$, $t_\mathrm{ERASE}$, pages per block & 100\,\textmu s$^\dagger$, 1\,ms$^\dagger$, 256 & A \\
TSV core channels, bandwidth & 2, 128\,GB/s each & A \\
ECC codeword / latency, $t_\mathrm{ctrl}$ & 4\,KiB / 100\,ns, 20\,ns & A \\
MOCS, max pending DLUs & 4096, 128 & S/A \\
Outstanding AXI IDs per port & 128--2048$^\dagger$ & A \\
\bottomrule
\end{tabular}
\end{table}

\subsection{Validation against the Specification}\label{sec:val}
\sys{} passes all 102 checks derived from the specification and from analytically computable quantities: link
efficiency for both link-layer budgets, the speed-grade $\times$ AXI-port matrix in both directions and full
duplex, the raw/$N$ port limit, replay, sideband and link-initialization timing, channel independence, DLU
striping, page-crossing rejection, cache reads, strict per-plane order, MOCS, thermal modes, all write and read
error codes, and read-after-write coherence. The isolated 4\,KiB read latency $L_0=2181.4$\,ns (sense 2000, ECC 100,
TSV 34, command 23, data-out 24\,ns) is reproduced exactly by the breakdown.

\textbf{Speed grades.} We report the \emph{maximum} bandwidth as the incremental rate $(B_2-B_1)/(T_2-T_1)$ of two transfers of $B$ and
$2B$ bytes per module, which cancels the fixed pipeline fill, and the \emph{single-transfer} bandwidth $B_2/T_2$
that a host would measure. In Table~\ref{tab:grades}, the cube's maximum bandwidth is within 0.01\% of the specification
in all three grades and the module's single-transfer read bandwidth within 0.32\%. Over the 1/2/4 AXI-port
matrix, the maximum-bandwidth error stays within 0.16\%, 0.04\% and 0.02\%, with no rule violation. The single-transfer error of writes is
$-$0.56\% to $-$0.78\% and of full duplex up to $-$1.17\%. This residual is the pipeline fill: the single-transfer error falls from 28\% at 1\,MiB to 0.17\% at 256\,MiB while the steady-state
error is below 0.03\% from 16\,MiB on. Against the budget of~\cite[\S5.1.2]{ocp2026hbf} (94/188\,GB/s with $\ell=15$) the error is
$-$0.31\% to $-$0.40\%. Because the 75\% efficiency is an input of Eq.~\eqref{eq:wire}, the experiment validates
that the base die, TSVs, planes and host concurrency keep the link saturated; the counter-experiments are
equally important: with 16 outstanding requests per port the SG3 cube delivers 0.478\,TB/s, with one plane per
bank 0.524\,TB/s and with 32\,GB/s TSVs 1.006\,TB/s, each with the expected resource saturated.

\begin{table}[t]
\centering
\caption{Bandwidth: simulation vs.\ specification (module: single transfer $B_2/T_2$; cube: maximum).}
\label{tab:grades}
\footnotesize
\setlength{\tabcolsep}{3pt}
\begin{tabular}{@{}lcccccc@{}}
\toprule
& \multicolumn{3}{c}{\textbf{Module, single (GB/s)}} & \multicolumn{3}{c}{\textbf{Cube, max.\ (TB/s)}} \\
\cmidrule(lr){2-4}\cmidrule(lr){5-7}
& Spec & Sim & Err & Spec & Sim & Err \\
\midrule
SG1 (8\,GT/s) & 48 & 47.84 & $-$0.32\% & 0.384 & 0.3838 & $-$0.01\% \\
SG2 (16\,GT/s) & 96 & 95.69 & $-$0.32\% & 1.536 & 1.5359 & $-$0.01\% \\
SG3 (32\,GT/s) & 192 & 191.38 & $-$0.32\% & 3.072 & 3.0719 & $-$0.005\% \\
\bottomrule
\end{tabular}
\end{table}


\subsection{Write Interference in Mixed Workloads}
\label{sec:mixed}
NAND program and erase times are not public, so we sweep them. Reads are open-loop Poisson arrivals of random 4\,KiB requests at 80\,GB/s (about half the random-read capacity of a module); writes are a steady stream of sequential 4\,KiB DLUs. Latency is measured from arrival. We characterize the write load by the write-induced plane utilization $U_w=(\text{write rate}/4\,\text{KiB})\cdot t_\mathrm{PROG}/\#\text{planes}$. 

\begin{figure}[t]
\centering
\includegraphics[width=\columnwidth]{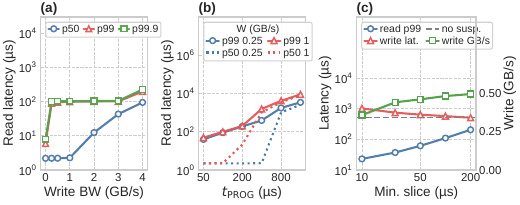}
\caption{Write interference on one SG3 module (reads at 80\,GB/s).}
\label{fig:mixed}
\end{figure}

\textbf{The tail degrades first.} At $t_\mathrm{PROG}=100$\,\textmu s (Fig.~\ref{fig:mixed}a), 0.25\,GB/s of writes---0.3\%
of the read traffic, $U_w=0.05$---raises the read p99 from 6\,\textmu s to 90\,\textmu s while p50 stays at
2.2\,\textmu s; p99 settles at $\approx t_\mathrm{PROG}$ as soon as more than 1\% of reads find their plane programming.
The median degrades only when $U_w$ approaches 0.4 (12.5\,\textmu s at 2\,GB/s, 95\,\textmu s at 4\,GB/s).

\textbf{$t_\mathrm{PROG}$ sets the scale, $U_w$ sets the cliff.} Fig.~\ref{fig:mixed}b shows p99 $\approx t_\mathrm{PROG}$ while
$U_w$ is small, and a collapse when write and read plane occupancy approach saturation: at 1\,GB/s, $t_\mathrm{PROG}$ of
400\,\textmu s ($U_w=0.76$) pushes the median to 1\,ms, and 800\,\textmu s halves the delivered read bandwidth.
Faster media suffer more in relative terms: the p99 inflation caused by the same write stream is 15$\times$ at
$t_R=2$\,\textmu s but 1.9$\times$ at 20\,\textmu s. Sequential DLU striping also synchronizes block boundaries,
so all planes erase together and read p99 tracks $t_\mathrm{ERASE}$ (1.2\,ms at 1\,ms, 5.2\,ms at 5\,ms).

\begin{figure}[t]
\centering
\includegraphics[width=\columnwidth]{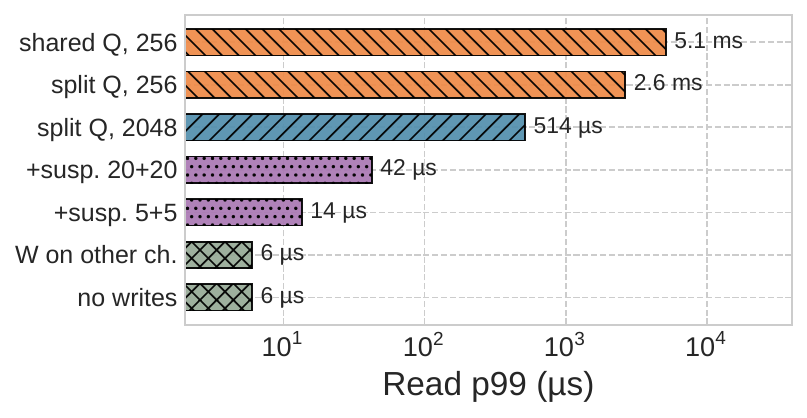}
\vspace{-20pt}
\caption{Read p99 under host and NAND mitigations.}
\vspace{-6pt}
\label{fig:mixedc}
\end{figure}

\textbf{The host matters as much as the NAND.} At $t_\mathrm{PROG}=400$\,\textmu s and 0.5\,GB/s
(Fig.~\ref{fig:mixedc}), a host that shares one queue and 256 outstanding IDs between reads and writes sees a read
p99 of 5.1\,ms, because blocked reads hold the outstanding budget and starve reads to idle planes; separate queues
reduce it to 2.6\,ms, 2048 outstanding reads to 514\,\textmu s, and placing writes on another channel removes the
interference (6\,\textmu s).

\textbf{Suspension needs a progress guarantee.} Program suspension~\cite{wu2012reducing} with 5\,\textmu s entry and
resume overheads cuts the read p99 to 13.5\,\textmu s, but unlimited suspension starves programs: only 0.12 of the
offered 0.5\,GB/s of writes complete in the measurement window (none at 20\,\textmu s overhead), and capping the
number of suspensions per program restores writes only by giving up the tail (p99 379\,\textmu s with 8). A
minimum program slice between suspensions provides a tunable trade-off (Fig.~\ref{fig:mixed}c): 25\,\textmu s
gives a 37\,\textmu s read p99 at 0.44\,GB/s of writes, 200\,\textmu s a 206\,\textmu s p99 at the full 0.5\,GB/s.

\subsection{AI Workloads: Model Weights and KV Cache}\label{sec:ai}
\textbf{Two access patterns.} During decode, \emph{weights} are read-only, identical for every sequence in a
batch, read layer by layer in a known order, and therefore prefetchable; the only dynamic element is MoE routing,
which reveals the experts of a layer only after its input is known. The \emph{KV cache} is per sequence, grows
with context, is read once per layer per token, and is appended every token. We place weights as the
specification recommends for single-model serving: each layer is striped in 4\,KiB DLUs over all channels so
that a layer read touches $4\,\text{KiB}\times N\times16$ in parallel~\cite{ocp2026hbf}. KV is placed layer-major (one
contiguous, channel-interleaved region per layer), and appends are buffered and flushed as full pages. Models
larger than one cube are striped over several cubes. Model shapes follow public configurations~\cite{grattafiori2024llama,yang2025qwen3,liu2024deepseek,team2025kimi,openai2025gptoss,jiang2024mixtral,deepseek2026v4,bai2025qwen2,qwen2026qwen35,meta2025llama4,meta2024llama32,mistral2024large}; weights are FP8.

\begin{figure}[t]
\centering
\includegraphics[width=\columnwidth]{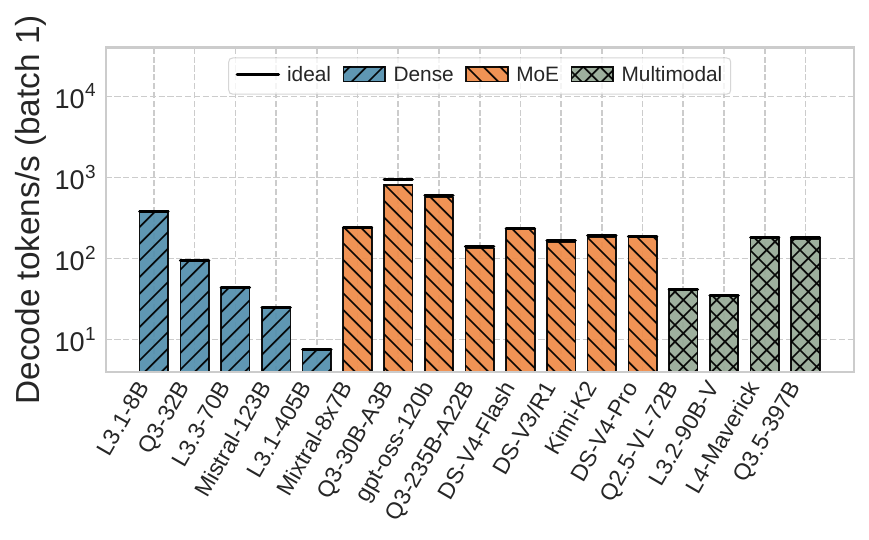}
\caption{Batch-1 decode bound on one SG3 cube (FP8 weights) for 17 models (bars) vs.\ the ideal bandwidth bound (lines).}
\label{fig:weightsa}
\end{figure}

\begin{figure}[t]
\centering
\includegraphics[width=\columnwidth]{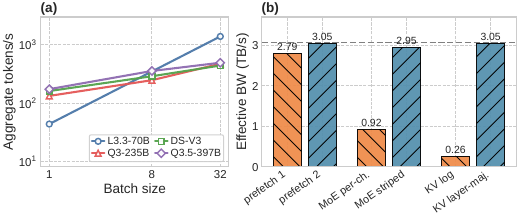}
\caption{(a) Aggregate decode throughput vs.\ batch size, dense vs.\ MoE. (b) Effective bandwidth of placement
choices: prefetch depth, MoE expert placement, KV layout.}
\label{fig:weightsbc}
\end{figure}

\textbf{Weights.} Fig.~\ref{fig:weightsa} shows the decode bound at batch 1. Dense models reach the ideal
bandwidth bound within 0.5\% (e.g., 43.5\,tok/s for Llama-3.3-70B, 7.6 for Llama-3.1-405B). MoE models are 1.5--12.5\%
below their ideal because expert reads cannot be issued before routing: each layer pays one $L_0$ that cannot be
overlapped, which matters most for small layers (Qwen3-30B-A3B: 814 vs.\ 931\,tok/s); an oracle that knows the
experts in advance recovers most of the gap. Batching reverses the picture (Fig.~\ref{fig:weightsbc}a): the union
of experts touched per layer grows from 8 to 162 for DeepSeek-V3 at batch 32, so its bytes per step grow from 37
to 432\,GB and its aggregate throughput only from 161 to 440\,tok/s, while a dense 70B model scales linearly to
1392\,tok/s. Placement decides whether the bound is reached (Fig.~\ref{fig:weightsbc}b): prefetching one layer
yields 2.79\,TB/s and two layers 3.05\,TB/s; experts confined to their own channels deliver 0.92\,TB/s versus
2.95\,TB/s when striped; the stripe size itself does not matter once a layer covers all channels, but 128
outstanding reads per channel are needed.

\begin{figure}[t]
\centering
\includegraphics[width=\columnwidth]{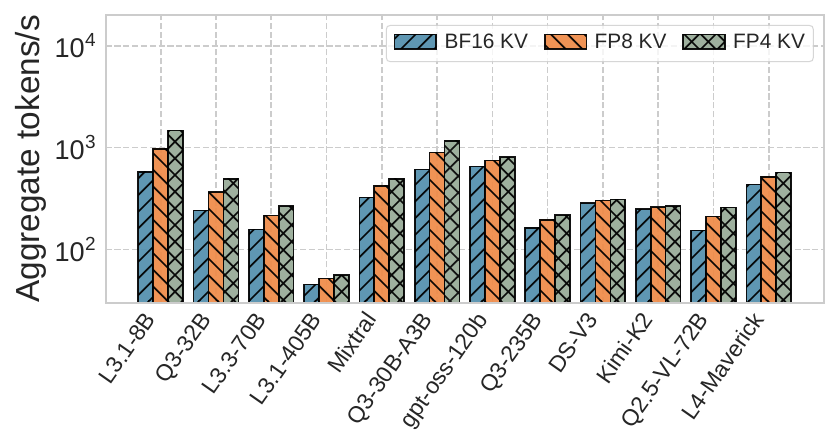}
\caption{Aggregate throughput at batch 8 $\times$ 32K context for BF16/FP8/FP4 KV (FP8 weights, SG3).}
\label{fig:kvcachea}
\end{figure}

\begin{figure}[t]
\centering
\includegraphics[width=\columnwidth]{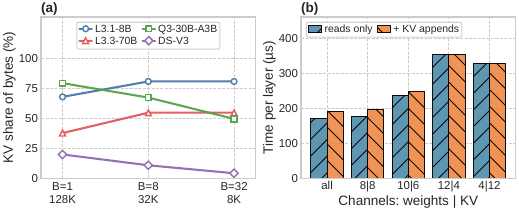}
\caption{(a) KV share of bytes read across serving points (BF16 KV). (b) Layer time when channels are partitioned
between weights and KV (8B-class model).}
\label{fig:kvrow}
\end{figure}

\textbf{KV cache.} Figs.~\ref{fig:kvcachea} and~\ref{fig:kvrow} combine weights and KV for 12 models, three KV precisions and three serving
points with similar total context (batch 1 $\times$ 128K, 8 $\times$ 32K, 32 $\times$ 8K). The benefit of KV
compression is proportional to the KV share of bytes read, which depends on the attention design: at batch 8
$\times$ 32K, Llama-3.1-8B (GQA, 128\,KiB/token in BF16) is 81\% KV-bound and gains 1.7$\times$ from FP8 KV and
2.5$\times$ from FP4, whereas DeepSeek-V3 with MLA (69\,KiB/token, 671\,B weights over two cubes) is 11\% KV-bound and
gains 9\% (Figs.~\ref{fig:kvcachea} and~\ref{fig:kvrow}a). Layout is critical: a naive interleaved log, where consecutive tokens of all
layers share pages, reads KV at 0.26\,TB/s instead of 3.05\,TB/s (Fig.~\ref{fig:weightsbc}b). Finally, partitioning
channels between weights and KV, which the specification proposes for endurance and capacity, is
performance-neutral only when the split follows the bytes each data type reads per layer (Fig.~\ref{fig:kvrow}b): for
an 8B-class model $8\,|\,8$ costs 3.6\% over sharing all channels, $10\,|\,6$ costs 38\%, and buffered KV appends add
another 5--11\%.

\section{Conclusion}
\label{sec:conclusion}

We presented \sys{}, a specification-guided discrete-event simulator of High-Bandwidth Flash. By decomposing OCP HBF v0.7.0 into different resources
and mapping them onto flow-level links, actors, mailboxes and semaphores, 
\sys{} reproduces the bandwidth of all three
speed grades within 0.32\% and lets contention emerge from the architecture. The model reveals effects that simpler abstractions miss: read tails that track $t_\mathrm{PROG}$ at a write load of 0.3\%, host queueing that amplifies interference to milliseconds, suspension that starves writes without a progress guarantee, and placement and routing effects that decide whether dense, MoE and multimodal LLMs reach the HBF bandwidth bound.
Future work will integrate \sys{} with existing LLM serving simulators to quantify how HBF affects end-to-end latency and throughput under realistic request arrivals and scheduling policies.
\clearpage
\bibliographystyle{IEEEtran}
\bibliography{ref}
\end{document}